# Simulation to Experiment Generalization in Reconstruction-Free Electrical Impedance Tomography: Machine Learning Predictions of Object Properties from Voltage Measurements

Yasna Hajikarimian, Zahra Karimi, Natalie Verdugo, Joseph H Schwab, Hamid Ghaednia

## Abstract

Electrical impedance tomography (EIT) is a noninvasive technique for estimating internal electrical conductivity distributions based on boundary voltage measurements. However, conventional image reconstruction continues to be challenging because the inverse problem is ill-posed. This study evaluates a deep learning method for direct localization and electrical characterization of inclusions without image reconstruction. A finite element model of a circular tank with 16 electrodes was used to generate 1 million numerical samples incorporating variations in inclusion position, size, conductivity contrast, background conductivity, excitation current, electrode contact impedance, and measurement noise. A two-branch one-dimensional convolutional neural network (1D-CNN) was trained exclusively on numerical inclusion data using 256 normalized differential voltage features to predict the inclusion's spatial region and logarithmic conductivity ratio. Evaluation on the held-out numerical test dataset yielded a region classification accuracy of 94.15% and a conductivity estimation coefficient of determination ($R^2$) of 0.9261. When applied to experimental measurements at 100 kHz without retraining, the model achieved region classification accuracies of 90.91% and 74.36% for acrylonitrile butadiene styrene (ABS) and dialysis inclusions, respectively. Conductivity estimation for dialysis inclusions achieved an $R^2$ of 0.4934, increasing to 0.6397 in a sensitivity analysis excluding one outlier. These promising results show the ability of a numerically trained deep learning model to gain both spatial and electrical information directly from experimental EIT measurements. Further improvement of the physical model, more precise calibration, experimental verification, and biological validation may facilitate the future translation of this approach toward human EIT applications.

## 1.Introduction

Electrical impedance tomography (EIT) is a noninvasive and radiation-free imaging procedure used to estimate the internal electrical properties of an object from its boundary’s measurements. [1–3] Electrical currents are injected through electrodes placed on the boundary, and the resulting voltage measurements are used to estimate changes in the internal conductivity distribution.[4] EIT has potential for continuous physiological monitoring because it is relatively inexpensive, radiation-free, and capable of repeated measurements.[5]

Using boundary measurements in conventional EIT methods to estimate internal properties is an ill-posed, nonlinear inverse problem, and environmental factors such as measurement noise, electrode contact impedance, and inaccuracies in the computational model can affect predictions. Therefore, small errors in the measured voltages can produce significant errors in the reconstructed conductivity image. [6] Mathematical electrode models, such as the complete electrode model, have been developed to represent the relationship between injected currents and measured voltages.[7,8] Conventional reconstruction methods and computational frameworks, such as EIDORS and

GREIT, have also been developed to estimate conductivity distributions from the measurements.[9,10]

However, conventional reconstruction methods rely on regularization, mathematical constraints, and prior assumptions to produce reliable results, and their performance remains sensitive to the selected reconstruction parameters, measurement noise, geometric domain, electrode placement, and forward-model inaccuracies.[6] Moreover, these limitations regularly result in low spatial resolution, blurred object boundaries, reconstruction artifacts, and inaccurate estimation of object size and location. [11] Therefore, researchers have increasingly studied data-driven approaches that use machine learning to learn the relationship between EIT voltage measurements and desired imaging or sensing outputs.

To overcome the limitations of EIT reconstruction, researchers have increasingly investigated machine learning approaches to learn the relationship between boundary voltage measurements and internal conductivity distributions. Deep learning methods, including convolutional neural networks (CNNs) and generative adversarial networks (GANs), have presented promising performance in reconstructing conductivity images from simulated EIT measurements.[12–16] However, when the sensing objective is to identify specific inclusion properties, reconstructing a complete conductivity image may not be necessary.[15] Huuhtanen and Jung[17] investigated multilayer perceptrons for direct anomaly localization, comparing regression and classification approaches using simulated EIT data. Similarly, Zhao et al. [18] used neural networks to estimate structural damage characteristics, including the number, size, and location of damaged regions, demonstrating EIT's potential to provide quantitative information beyond reconstructed images.

In a related experimental study, Ghaednia et al.[19] used phantom measurements in EIT to detect load-induced deformation and distinguish failure mechanisms in self-sensing bone cement. Keiderling et al.[20] have further explored machine-learning algorithms related to EIT voltage measurements for sample-position tracking, failure classification, and defect characterization.

More recently, Ikuno and Kaneko[21] introduced a task-oriented localization framework that estimated object positions using radial and angular probability distributions, reducing the computational requirements associated with full conductivity reconstruction. All these studies together point to the potential of task-specific machine learning methods to estimate spatial and physical properties directly from EIT measurements.[22]

Despite these advancements, transferring machine learning models developed on simulated EIT measurements to physical experiments is still difficult because numerical models may not fully represent the electrical conditions encountered in experimental systems. [23–25] Varied ranges in electrode contact impedance, background conductivity, injected current, and measurement noise can influence boundary voltage measurements and introduce distinctions between simulated and experimental data.[26–28] Jeschke et al. [29] demonstrated that differences in electrode positioning can affect reconstruction performance and that incorporating such variations during training can improve the robustness of learning-based EIT methods. Although this study focused on electrode displacement rather than contact impedance, it emphasizes the importance of accounting for differences between simulation and experimental measurement conditions. Furthermore, the task-oriented localization framework developed by Ikuno and Kaneko[21] did not specifically include electrode contact impedance and considered a fixed inclusion size, leaving the effects of varying electrical conditions and inclusion characteristics for further investigation. These considerations motivate learning-based EIT approaches that include experimentally informed electrical variability while directly estimating inclusion-related properties from the boundary voltage measurements. A key remaining question is whether such approaches can reliably classify inclusion regions and estimate conductivity when applied to previously unseen experimental EIT measurements.

To address these challenges, this study introduces a reconstruction-free EIT framework to train one-dimensional convolutional neural network (1D-CNN) based on simulation data for direct inclusion-region classification and conductivity estimation and can be directly applicable to experimental data.

## 2. Materials and Methods

A finite element model (FEM) representing experimental system developed by Karimi et.al [30] was used to generate one million simulated samples under varying electrical conditions, with parameter ranges from the experimental measurements to account for uncertainties in injected current and electrode contact impedance. [30] Next, the two-branch 1D-CNN was trained on simulated voltage measurements to classify inclusion regions and estimate conductivity. Finally, the trained model was evaluated using held-out simulated data and previously unseen experimental measurements to assess its prediction accuracy and generalization to physical experiments.

### 2.1. Experimental Setup

The experimental data used in this research were obtained from the Arduino-based EIT system developed by Karimi et al.[30] The experimental setup consists of a cylindrical tank made from polyethylene terephtalate glycol (PETG) with an internal diameter of approximately 149 mm and an electrolyte fill with the height of 25 mm. The inner wall of the tank was surrounded by 16 silver wire electrodes with 22.5 degree angular interval distance. The Arduino GIGA R1 WIFI microcontroller was used to control excitation and voltage measurements via discrete current source circuit and three analog multiplexers.

There were two types of inclusions in this experiment setup. The first was a hollow, electrically insulating acrylonitrile butadiene styrene (ABS) cylinder with 30 mm outer diameter, wall thickness of 2 mm and 55 mm height. The second inclusion was a series of dialysis bags filled with KCl solutions of different concentrations to provide different conductivity contrasts with the surrounding electrolyte. The KCl solutions had known conductivities that were determined for the experiment. Inclusions were positioned in three locations, 120 degrees apart and 40 mm distance from the center of the tank. They were situated close to electrode pairs 1-16, 6-7 and 12-13.

The experimental system used adjacent current injections with voltage readings taken consecutively from all 16 electrodes for each of the 16 injection patterns. This generated 256 voltage readings per excitation frequency ( 1 to 180 kHz). For the present study, we restricted our analysis on 100 kHz measurements to asses the simulation trained neural network at single excitation frequency. The corresponding empty tank measurements were used as the reference for each experimental acquisition.

To maintain consistency between experimental measurements and the FEM simulated dataset, a residual angular offset of -2.8125 degree was applied to the experimental inclusion coordinates to match the ground positions into the line with the FEM system which is shown in figure 1. The resulting voltage differences between the inclusion and empty tank measurements were then normalized by the the empty tank differential voltages which were the 256 inputs for the CNN.

Overall, the experimental evaluation dataset used in this study consisted of 55 ABS and 39 dialysis measurements each at 11 frequencies. Six of the total number of experimental dialysis cases were removed due to having zero values in empty tank reference channel. The known inclusion positions formed the ground truth for the three-region classification task. For the dialysis inclusions, the experimentally measured conductivities of both the inclusion and tank solutions were used to compute log10(C/Ct) which was the regression target. The ABS measurements were used for the region classification task only and not for any conductivity regression as the ABS object acts as an insulator and has zero conductivity. Essentially, the experimental inclusion measurements were used solely for model evaluation and were not used in any neural network training.

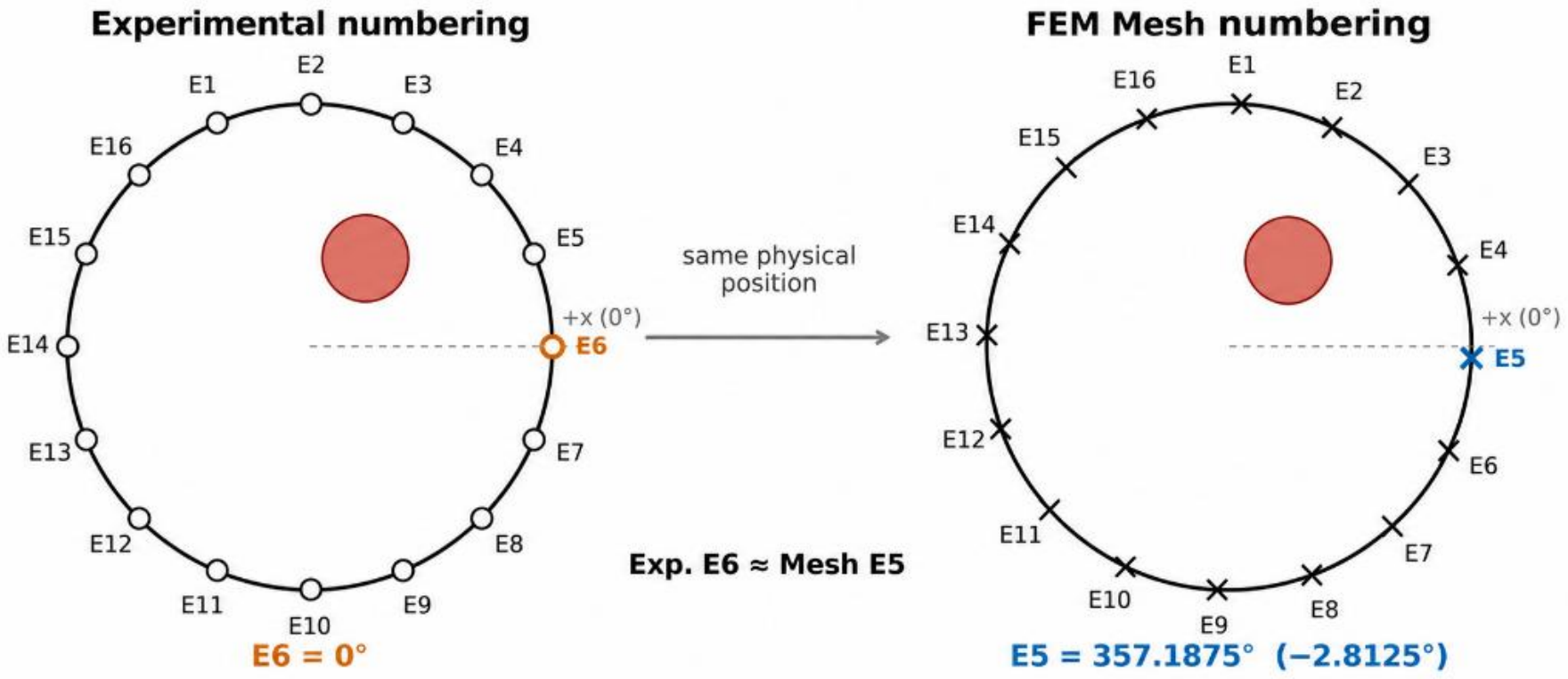

**Figure 1.** Comparison of experimental (left) and simulation electrode configurations (right).

## 2.2. FEM-Based Forward Simulation and Dataset Generation

A two-dimensional finite element model (FEM) of a circular 16-electrode EIT system was made using Mesh containing 573 nodes and 1080 elements to represent the computational domain. The nodes coordinate then were scaled to make the simulated tank with 75 mm radius in order to represent the experimental tank with the radius of approximately 75 mm(74.5 mm). Therefore, this computational domain was used to generate the numerical simulated database. The simulation parameters were defined to represent the experimental tank dimensions and object characteristics. The background conductivity varied between 0.05 and 1.35 S/m. The radial position of the inclusion center was varied between 0.05 and 0.80 times the tank radius, with angular positions distributed over the full 360 degree domain. The inclusion radius ranged from 0.15 to 0.35 times the tank radius, considering it to not overlap with the tank boundary. The inclusion to background conductivity ratio ranged from 0.05 to 100, including both less conductive and more conductive inclusions relative to background solution. These ranges were introduced to improve the generalizability of the trained network across different conditions. Then, the forward problem was solved to calculate boundary voltage measurements resulting from current injection through those 16 electrodes, providing the simulated electrical responses used to construct the training database.

Since the injected current and electrode contact impedance in the experimental system were unknown, a minimum-error calibration procedure was performed by comparing FEM-simulated and experimental empty-tank voltage measurements at 100 kHz. The comparison was used as a basis for the selection of simulation current and contact impedance ranges rather than assuming fixed values. These ranges were subsequently included in the generation of the final one-million-sample database, including variations in background conductivity, injected current, inclusion properties, measurement noise and electrode-specific contact impedance variations with zero to three electrodes assigned elevated contact impedance values. To include varied contact impedance conditions, the baseline electrode contact impedance was randomly selected between 0.001 and 0.050 $\Omega \cdot m^2$. Each electrode's contact impedance was independently varied by ±15% relative to the sampled baseline. Additional contact-impedance variations were introduced by randomly selecting zero, one, two, or three electrodes per sample, with probabilities of 70%, 18%, 9%, and 3%, respectively. The contact impedances of the selected electrodes were multiplied by randomly sampled factors ranging from 0.05 to 20.

## 2.3. Machine Learning Model

A one-dimensional convolutional neural network (1D-CNN) with two output branches was developed to directly predict inclusion properties from the simulated EIT voltage measurements without reconstructing a conductivity image. The model was trained using the one-million-sample FEM database described in Section 2.1, with each sample represented by 256 relative-voltage features calculated from the normalized relative voltages, calculated as the difference between the object-containing and empty-tank differential voltage measurements, divided by the corresponding empty-tank differential voltage measurements.

The model was designed to complete two prediction tasks: inclusion-region classification and conductivity regression. A convolutional feature-extraction network included three convolutional layers with 32, 64, and 128 output channels. The convolution layers used kernel size of 5,5 and 3 and padding value of 2, 2 and 1 respectively, followed by a rectified linear unit (ReLU) activation function and max-pooling with a pool size of 2 in each layer as shown in figure 2. The next step was to flatten the resulting feature maps into a 4,096-dimensional vector. Then it passes through two shared fully connected layers that reduces the feature number to 256 and then 128. This shared layers then branched out to two prediction branches. The classification branch must predict the inclusion region among three predefined spatial regions, while the regression branch has to estimate the logarithmic conductivity ratio, $\log_{10}(C/Ct)$, where C represents the inclusion conductivity and Ct represents the tank conductivity. Lastly, there are fully connected hidden layer with 64 neurons in each branch , followed by an output layer with 3 neurons for region prediction or 1 neuron for logarithmic conductivity ratio, $\log_{10}(C/Ct)$ prediction.

The simulated dataset was then divided into training, validation, and testing parts (70%, 15%, and 15%, respectively). The model was trained based on the simulated voltage features and their corresponding region and conductivity parameters, while the validation part was used to monitor model performance and select the trained model. Finally, the generated model was evaluated on the held-out simulated test set to assess region-classification accuracy and conductivity-regression performance before its application to experimental EIT measurements.

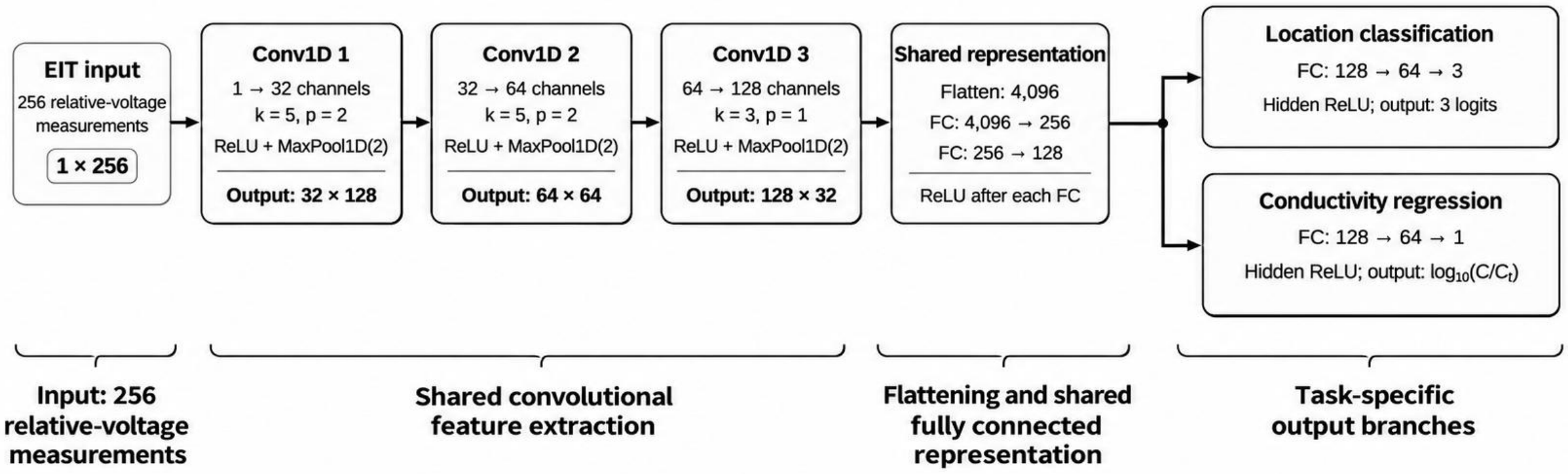

**Figure 2.** Proposed 1 Dimensional Convolutional Neural Network Model Architecture for three region inclusion classification and logarithmic conductivity ratio prediction from 256 normalized voltage difference measurements.

## 3. Results and Discussion

The initial part of the research began by generating a numerical EIT dataset using finite-element forward simulations with varied inclusion parameters and electrical properties. In order to have a better correspondence between the simulated and experimental measurements, the FEM mesh geometry was modified to match the experimental tank dimensions closely, and an empty-tank calibration was performed to estimate the effective injected current and electrode contact impedance. The calibration results then were used to select a broader-range parameter value for generating the final numerical dataset. Thereby, enabling the simulations to account for variability and uncertainty in experimental measurement conditions. The generated database was used to train and evaluate the proposed CNN, first on a held-out numerical test set and then on experimental data for ABS and dialysis inclusions. The results are then interpreted and the limitations related to numerical assumptions and simulation-to-experiment contrasts are discussed.

### 3.1. Numerical Dataset Generation, Geometric Correction, and Calibration

The simulations generated boundary-voltage measurements for a circular tank with 16 electrodes surrounded, including inclusions with varying locations, sizes and conductivity contrasts. Although the inclusion radius was varied during numerical data generation, it was not treated as a prediction target due to only having a fixed value for the experimental object. For each sample, the voltages value of the homogeneous and inclusion-containing domains were used to calculate 256 normalized relative-voltage features. Each input to the proposed 1D-CNN model was defined as the difference between the inclusion-containing and homogeneous voltage measurements, divided by the corresponding homogeneous voltage measurement.

To ensure about geometry consistency and voltage measurement agreement between simulation and experiment data, the geometry of the original FEM mesh, containing 573 nodes and 1,080 triangular elements, was scaled from a radius of approximately 66.5 mm to 75 mm, which closely matched the experimental tank radius of 74.5 mm. Also, an empty tank calibration was performed using 36 experimental measurements at 100 kHz under different background conductivity conditions. A common electrode contact impedance and effective injected current were estimated by minimizing the error between the simulated and experimental empty-tank voltage responses.

The calibration resulted in an injected current of 70.443 mA and a common electrode contact impedance of 0.019779 $\Omega \cdot m^2$, with a joint normalized root-mean-square error (NRMSE) of 19.015% and a mean voltage-pattern correlation coefficient of 0.982. Instead of limiting the simulations to only these fitted values, broader ranges of 40–270 mA for the current and 0.001–0.050 $\Omega \cdot m^2$ for the contact impedance were selected to apply for uncertainty and variability in experimental acquisition conditions. Electrode-dependent contact-impedance variations and independent Gaussian measurement noise were also added into the numerical simulations to make the simulation more realistic.

The final numerical database comprised 1,000,000 samples generated and used to train and evaluate the proposed two-branch 1D-CNN.

## 3.2 1D CNN model performance

For training the model using 1 million generated dataset samples, the data was randomly split into training (70%), validation (15%), and held-out testing (15%) subsets, representing 700,000, 150,000, and 150,000 samples, respectively, using a fixed random seed to ensure reproducibility. The network used a shared convolutional feature extractor with two outputs: one to classify the inclusion into three predefined spatial regions and another for estimating the logarithmic conductivity ratio, $\log_{10}(C/Ct)$.

The training and validation loss curves are shown in Figure 3. The network was trained for up to 100 epochs and the best performing checkpoint was selected based on the validation loss. Then the network was evaluated on the held out numerical test set that was not used in either the training or the validation.

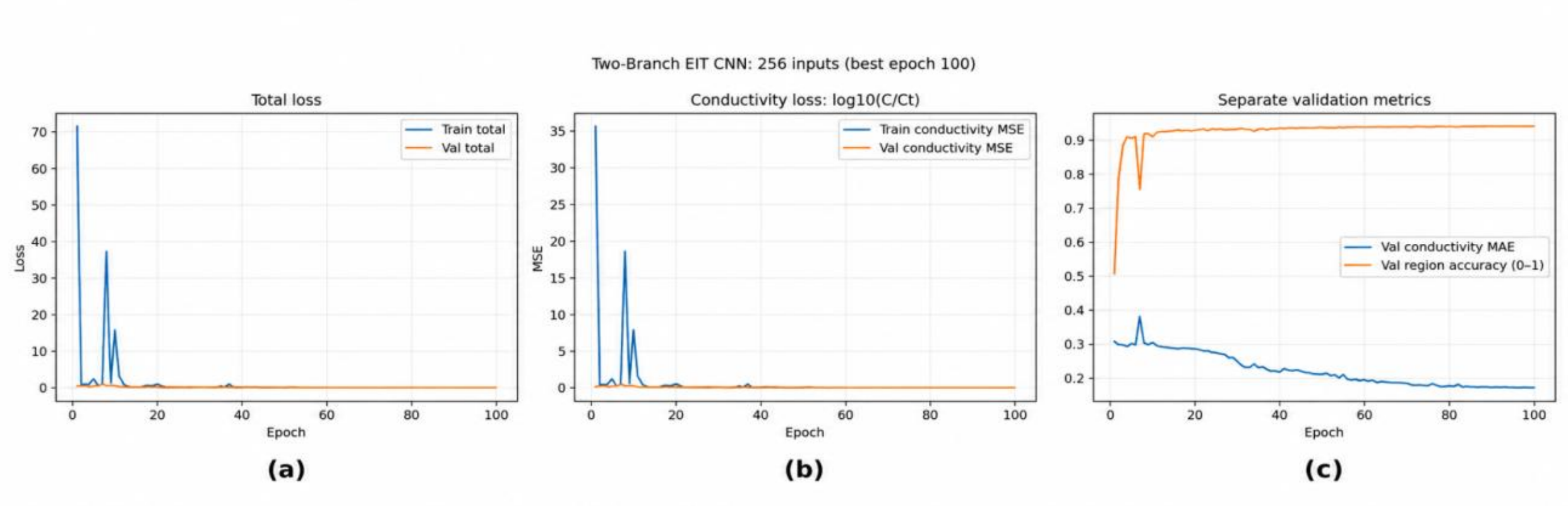

**Figure 3.** Training and validation results of the two-branch 1D-CNN over 100 epochs using the simulated dataset: (a) total training and validation loss, (b) training and validation mean-squared error for $\log_{10}(C/Ct)$, and (c) validation region-classification accuracy and logarithmic conductivity-ratio mean absolute error.

The model achieved a region classification accuracy of 94.15% and logarithmic conductivity-ratio estimation, with a mean absolute error (MAE) of 0.1695, a root-mean-square error (RMSE) of 0.2586, and a coefficient of determination ($R^2$) of 0.926, as a result of 150,000 held-out test. Figure 4 illustrates the classification matrix and a comparison between predicted and reference $\log_{10}(C/Ct)$ values.

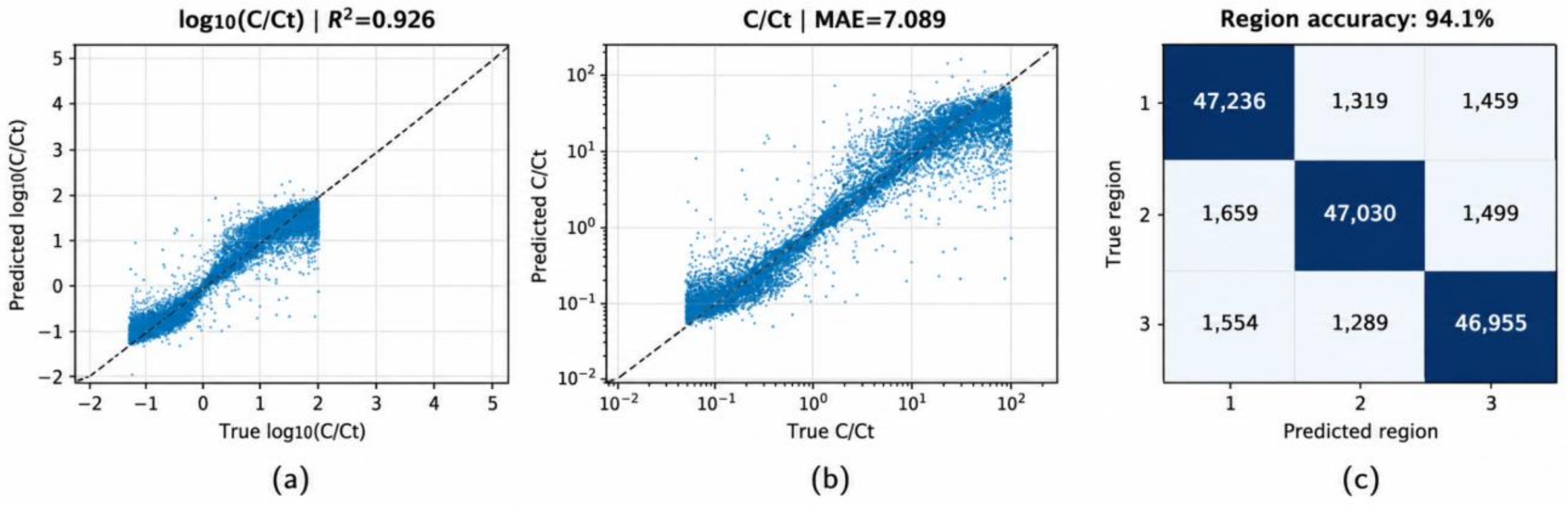

**Figure 4.** Performance of the two-branch 1D-CNN on the 15% held-out numerical test dataset : (a) predicted versus true logarithmic conductivity ratio, $\log_{10}(C/Ct)$; (b) predicted versus true conductivity ratio, C/Ct; and (c) region accuracy for three-region inclusion classification.

These results evaluated the model’s ability to generalize to the numerical inclusion configurations inside the simulated dataset range. Although the numerical database included variations in inclusion geometry, conductivity contrast, injected current, contact impedance, and measurement noise. However, numerical testing alone cannot prove whether the trained model could predict physical measurements. Therefore, the next step was to evaluate the trained model on experimental ABS and dialysis inclusions.

### 3.3. Experimental Validation Using ABS and Dialysis Inclusions

The proposed trained model was evaluated on experimental EIT measurements with including two inclusion conditions: one contained acrylonitrile butadiene styrene (ABS) and the other one contained electrolyte-filled dialysis inclusion. The experimental data at 100 kHz were converted to the same 256-dimensional normalized relative-voltage input used during numerical training. The goal of this step was to asses the ability of the simulation trained network to generalize to the experimental EIT measurements which model has never seen.

A total of 94 experiment cases at fixed frequency of 100 kHz were evaluated including 55 ABS and 39 dialysis measurements. For the ABS inclusions, the model was able to classify 50 of 55 cases correctly, resulting in a region classification accuracy of 90.91%. For the dialysis inclusions, 29 of 39 cases were correctly classified, with an accuracy of 74.36%. The classification confusion matrices are shown below, in Figure 5.

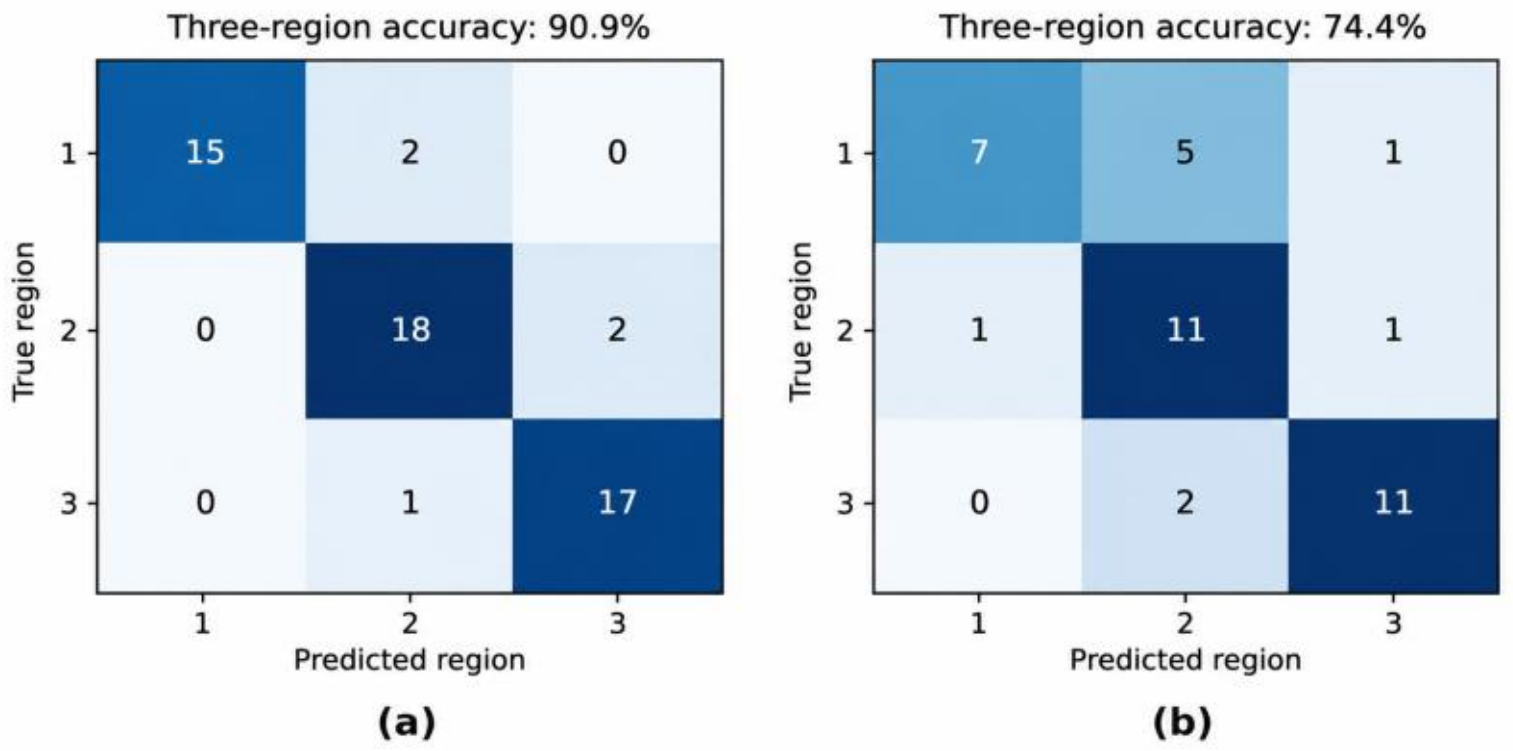

**Figure 5.** Three-region confusion matrices for experimental classification performance of the 1D-CNN model using (a) ABS inclusions and (b) dialysis inclusions

The ABS inclusions were treated like an electrically insulating objects due to having an approximately zero conductivity and therefore ABS cases were evaluated for region classification only. On the other hand, the dialysis inclusions included electrolyte solutions in it with conductivity, which allowed for the logarithmic conductivity branch prediction. For the 39 dialysis cases, the model achieved a mean absolute error (MAE) of 0.5137, a root-mean-square error (RMSE) of 0.6673, and a coefficient of determination ($R^2$) of 0.4934 for logarithmic conductivity-ratio prediction that is shown in figure 6. Also, the residual-based sensitivity analysis using the interquartile range (IQR) criterion identified one outlier. After excluding that single outlier, $R^2$ increased to 0.6397 for the remaining 38 measurements, highlighting the sensitivity of the regression performance to individual large prediction errors.

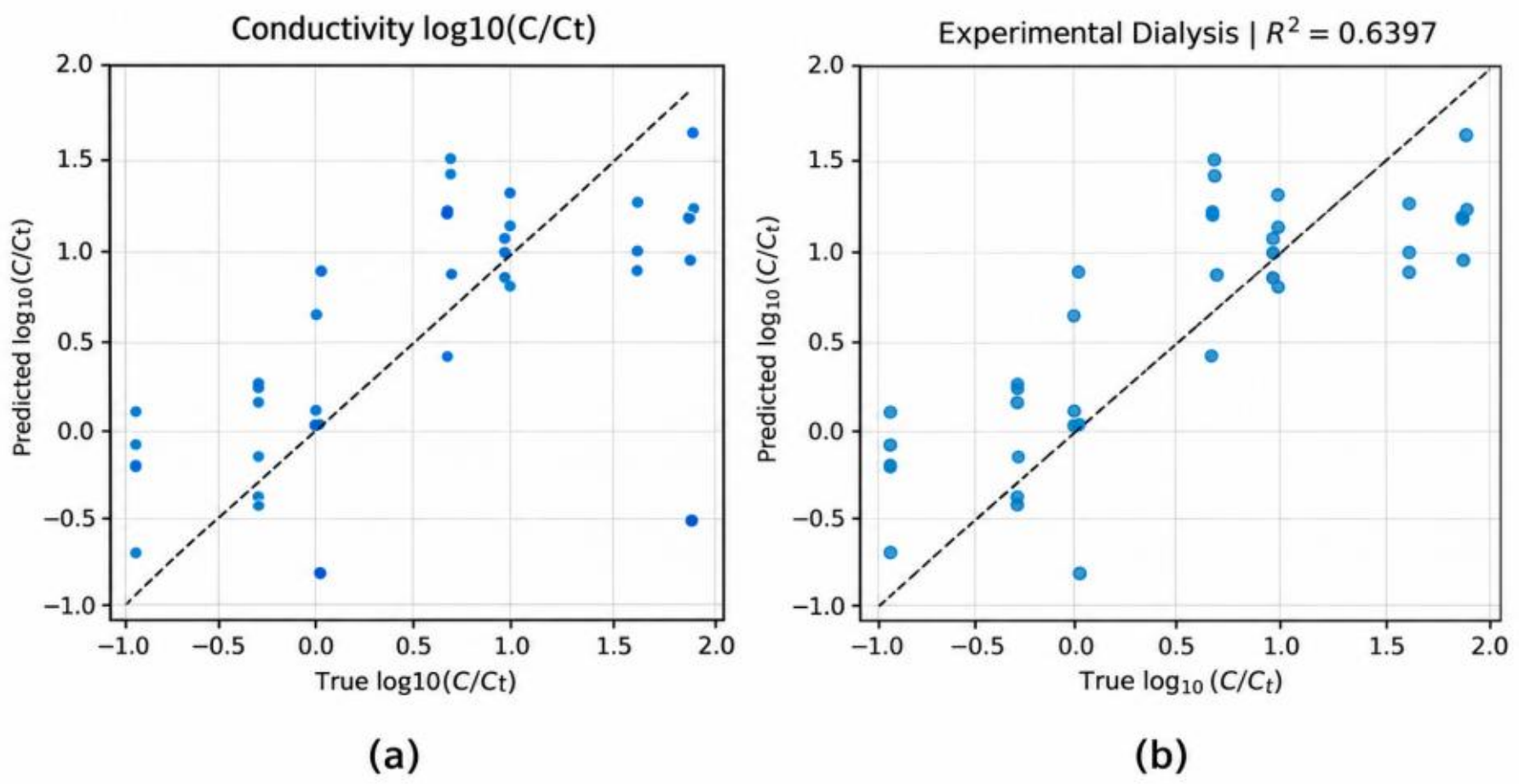

**Figure 6.** Comparison of predicted and true logarithmic conductivity ratios, $\log_{10}(C/Ct)$, (a)for 39 experimental dialysis cases (b)for 38 cases, excluding one outlier. The dashed diagonal line represents perfect prediction.

The experimental evaluation shows that the model is able to identify the inclusion regions physical EIT voltage measurements without requiring image reconstruction. The remaining contrast between the simulation and experimental model performance likely stems from differences in inclusion representation and uncertainties in conditions in the experimental measurement.

### 3.4. Limitations

There are some limitations in this study that should be considered when interpreting the model performance on the experimental data and addressing them in future studies could potentially improve the results.

First, the actual experimental injected current and individual contact impedance were not measured; they were estimated using the empty-tank calibration method. Previous EIT experiments have shown that estimating electrode contact impedances individually can improve the representation of boundary measurements, while also assuming a common impedance for all electrodes may not be sufficient in many cases.[31] Second, the independent Gaussian noise added during the model training phase was intended to represent noise; however, the experiment may have included other noise sources, such as electrode polarization and temporal baseline drift. Previous evaluations of experimental EIT systems have emphasized the importance of measurement noise and temporal voltage drift, which may not be fully shown by simulated numerical noise assumptions.[32]

Third, the simulated inclusions were represented as simple homogeneous circular objects, while the experimental dialysis inclusions were KCl in bags enclosed by ion-permeable membranes. All of these may have led to a difference between simulated and experimental voltage responses.

### 3.5 Future Directions

The findings of this research was promising regarding the prediction of the simulation-trained one-dimensional convolutional neural network (1D-CNN) for electrical impedance tomography (EIT)-based inclusion localization and logarithmic conductivity-ratio on experimental data. Future research should focus on reducing experimental uncertainties in injected current and electrode contact impedance and using realistic measurement noise. Considering these limitations and improving them, could help in the translation of this method to human EIT applications. Although, additional validation using anatomically realistic models and biological tissues is required before using in clinical setting.

## 4. Conclusions

This research demonstrated the potential of a simulation-trained deep learning model for direct inclusion localization and estimation of conductivity contrast using voltage measurement from EIT. A two branch 1-dimensional convolutional neural network (1D-CNN) was trained on one million FEM generated samples with 256 normalized voltage measurements as input. The model was trained to simultaneously predict the inclusion location and the logarithmic conductivity ratio (log10(C/Ct).

On the held out numerical test set the model gained 94.15% region classification accuracy and an $R^2$ of 0.9261 for conductivity ratio prediction. Then the model was tested on the experiment, where it achieved 90.91% and 74.36% classification accuracy for ABS and dialysis inclusions respectively. For experimental conductivity estimation, the model obtained an $R^2$ of 0.4934 which improved to 0.6397 after removing one of the residual based outliers.

These promising results show that the deep learning model trained specifically on numerical simulations can extract both spatial and electrical information directly from experimental EIT voltage data. There are still some inconsistencies between the numerical and experimental conditions, but further improvements in the physical model, calibration and biological validation could support the future transfer of this approach to human EIT.